\pdfoutput=1
\documentclass[10pt,twocolumn]{article}
\usepackage[a4paper,margin=1.8cm,columnsep=0.7cm]{geometry}
\usepackage{amsmath,amssymb}
\usepackage{graphicx,xcolor,booktabs}
\usepackage[super,sort&compress,comma]{natbib}
\usepackage[colorlinks=true,linkcolor=blue!50!black,urlcolor=blue!50!black,citecolor=blue!50!black]{hyperref}
\usepackage{bm}
\usepackage{caption}
\usepackage{float}
\graphicspath{{figures/}}

\newcommand{\Kerr}{{\rm Kerr}}

\title{\textbf{Gravitational waves and pulsar timing can tell a rotating black-hole mimicker from a Kerr black hole}}
\author{Ulf Danielsson$^{*}$ and Suvendu Giri$^{*}$\\[0.4em]
  {\normalsize Department of Physics and Astronomy, Uppsala University, SE-751 08 Uppsala, Sweden}}
\date{}

\makeatletter
\renewcommand\paragraph{\@startsection{paragraph}{4}{\z@}{1.2ex \@plus .4ex \@minus .2ex}{-1em}{\normalfont\normalsize\bfseries}}
\makeatother
\begin{document}
\twocolumn[{
    \begin{@twocolumnfalse}
      \vspace*{-1.5em}\hfill{\small UUITP-32/26}\par\vspace{-2.5em}
      \maketitle
      \vspace{-2.5em}
      \begin{center}
        \begin{minipage}{0.85\textwidth}\small
          \noindent
          GW241011 gave the first informative measurement of the shape of a black hole, finding its spin-induced quadrupole moment
          within about ten per cent of Kerr's. For a black hole the horizon fixes this shape through the mass and spin. A horizonless mimicker
          can have a different shape but is testable only if its physics fixes that shape. This is so for the black shell, motivated by
          string theory, in which a thin shell of matter surrounds a bubble of anti-de Sitter space and thermal equilibrium fixes the shape with
          no free parameter. It looks like a Kerr black hole in X-ray observations but is $4\%$ more oblate than Kerr at the
          spin of GW241011's primary, consistent with the measurement. A single such event in Cosmic Explorer, a few tens at planned LIGO
          sensitivities or, if one is found, a pulsar orbiting Sagittarius~A* could tell the two apart.
        \end{minipage}
      \end{center}
      \vspace{1.5em}
\end{@twocolumnfalse}}]
{\renewcommand{\thefootnote}{\fnsymbol{footnote}}\footnotetext[1]{Both authors contributed equally and are listed alphabetically.}}

\begin{figure*}[t]\centering
  \includegraphics[width=\linewidth]{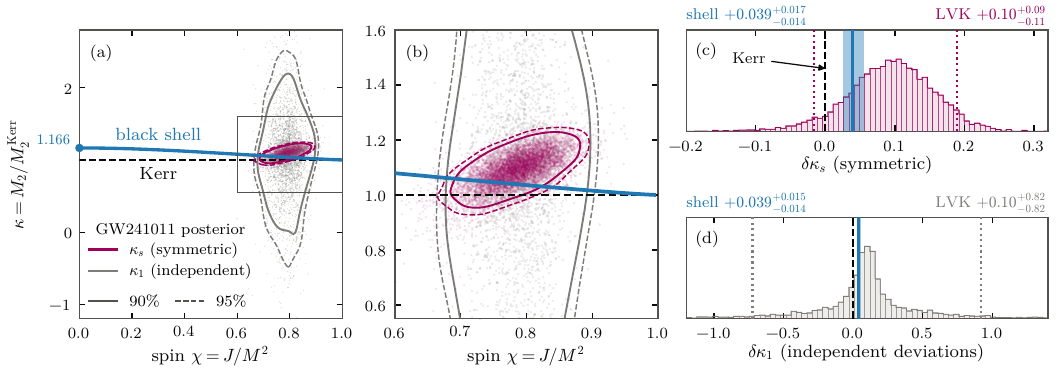}
  \caption{\textbf{The quadrupole of the black shell and GW241011.} \textbf{a}, Ratio $\kappa=M_2/M_2^\Kerr$ of the quadrupole to Kerr's
    for the black shell (blue) and for Kerr (dashed) against the spin, with the GW241011 posterior\cite{LVK:2025zenodo241011} for the
    primary from the two LVK analyses: the symmetric deviation with $\delta\kappa_a=0$ ($\kappa_s$, magenta) and independent deviations
    ($\kappa_1$, grey). Dots are posterior samples, and the solid and dashed contours enclose 90\% and 95\% of them. \textbf{b}, Close-up of
    the boxed region in \textbf{a}. \textbf{c},~\textbf{d}, Posteriors of $\delta\kappa_s$ and $\delta\kappa_1$ (dotted lines, central
    90\%), compared with the black-shell prediction at the primary's measured spin (blue line at the median spin, band over its 90\%
    interval) and with Kerr (dashed). The numbers above each panel are medians and 90\% intervals.}
  \label{fig:2}
\end{figure*}

\begin{figure*}[t]\centering
  \includegraphics[width=\linewidth]{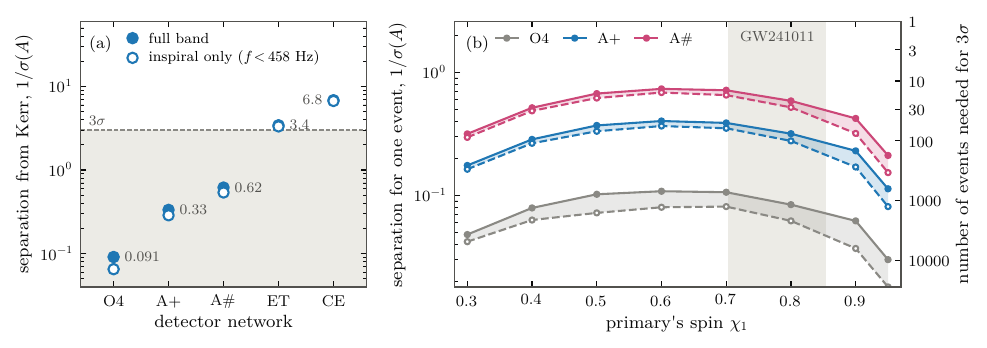}
  \caption{\textbf{When gravitational waves can tell the black shell from Kerr.} Expected separation of the black shell from Kerr in
    standard deviations, $1/\sigma(A)$, where $\sigma(A)$ is the Fisher-matrix uncertainty of the amplitude $A$ of the predicted deviation
    ($A=0$ for Kerr, $A=1$ for the black shell; Methods). Filled symbols and solid lines use the full signal, open symbols and dashed lines
    the inspiral only. \textbf{a}, A GW241011-like source observed with the current (O4) and planned detector networks; grey, below
    $3\sigma$. \textbf{b}, The same source as a function of the primary's spin, with the 90\% interval of GW241011's primary spin in grey.
    The right axis gives the number of such events needed for $3\sigma$ when they are combined, $N=9\,\sigma(A)^2$.}
  \label{fig:3}
\end{figure*}

\begin{figure*}[t]\centering
  \includegraphics[width=\linewidth]{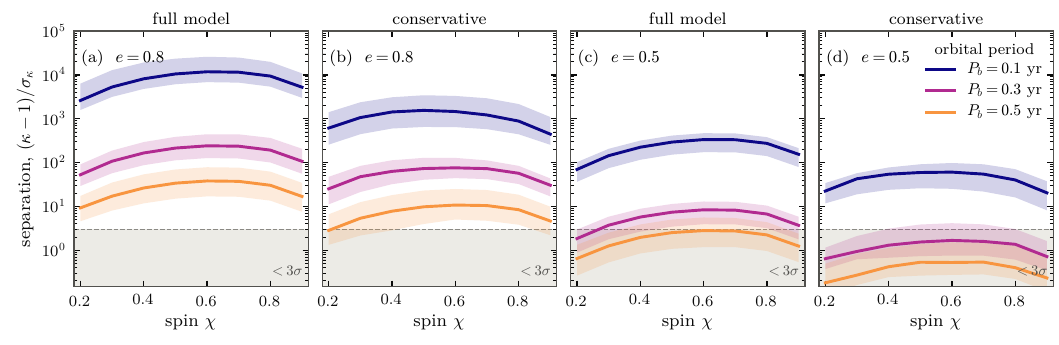}
  \caption{\textbf{Pulsar timing around Sgr~A*.} Expected separation of the black shell from Kerr, $(\kappa-1)/\sigma_\kappa$ in
    standard deviations, for five years of weekly timing with a precision of $100\,\mu$s, against the spin $\chi$ of Sgr~A*, for orbital periods
    $P_b=0.1$, $0.3$ and $0.5$\,yr (blue, magenta, orange). Lines are medians over 16 orientations of the spin of Sgr~A*, and bands span
    the central 68\%. Grey, below $3\sigma$. \textbf{a},~\textbf{b}, Eccentricity $0.8$. \textbf{c},~\textbf{d}, Eccentricity $0.5$.
    \textbf{a},~\textbf{c}, Full timing model. \textbf{b},~\textbf{d}, Conservative analysis, in which the secular precession of the orbit
    and the amplitudes of the Einstein and Shapiro delays are fitted freely.}
  \label{fig:4}
\end{figure*}

The horizon of a black hole is where gravity and quantum mechanics are hardest to reconcile\cite{Hawking:1976ra,Almheiri:2012rt}. For
this reason, objects without a horizon that are as compact and as dark as black holes have been proposed as alternatives to
them\cite{Cardoso:2019rvt,Bambi:2025wjx}. Gravitational
waves can test such black-hole mimickers by measuring their shape, which for a black hole is fixed by the Kerr
geometry\cite{Carter:1971zc,Robinson:1975bv}. The mass $M$ and angular momentum $J$ of a Kerr black hole determine all of its multipole
moments\cite{Geroch:1970cd,Hansen:1974zz}, including the spin-induced mass quadrupole moment that measures its rotational flattening,
$M_2^\Kerr=-J^2/(Mc^2)=-\chi^2G^2M^3/c^4$, where $\chi\equiv cJ/(GM^2)$ is the dimensionless spin. The binary black-hole merger GW241011 gave the first informative measurement of this quadrupole and found it consistent with Kerr to
about ten per cent\cite{LIGOScientific:2025brd}. Here we work out what such measurements can say about the black shell, a mimicker whose
shape is fixed by thermodynamics. At the spin of GW241011's primary the black shell is $4\%$ more oblate than Kerr, which is consistent with
that event. A single such event in Cosmic Explorer (marginally in the Einstein Telescope) or a few tens of events at planned LIGO
sensitivities could tell the two apart, and so could five years of timing of a pulsar on a close orbit around Sagittarius~A*, the
supermassive black hole at the centre of our Galaxy, if such a pulsar is found (Figs.~\ref{fig:2}--\ref{fig:4}).

\begin{figure}[t]\centering
  \includegraphics[width=\columnwidth]{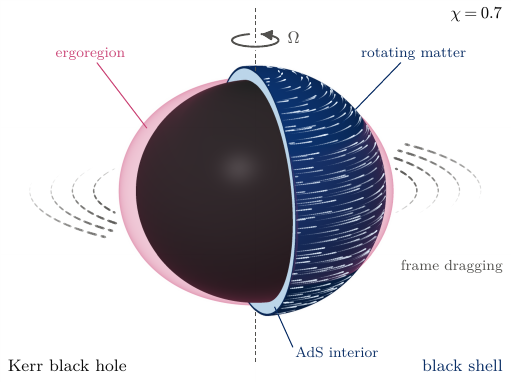}%
  \caption{\textbf{The rotating black shell beside the Kerr black hole.} A Kerr black hole (left) and a black shell (right) of the same
    mass and spin, $\chi=0.7$, joined on a plane through the spin axis (dashed). The surfaces are drawn to scale from the solutions: the
    horizon and ergosurface of the Kerr metric, and the shell and ergosurface of the computed black shell, all in the Boyer--Lindquist
    coordinates of Kerr. The shell lies a little outside where the horizon would be, and the cut-away shows its AdS interior (light blue).
    Both are surrounded by an ergoregion (pink), which for the black shell is a band around the equator. Only the overlays are schematic:
    the white streaks show the matter on the shell, which rotates rigidly with angular velocity $\Omega$, and the dashed arcs show the
    dragging of frames outside, which weakens with distance.}
  \label{fig:1}
\end{figure}

The theorems that single out the Kerr geometry assume a horizon. Without one, the shape of an object is set by what it is made of, as
the flattening of a neutron star is set by its equation of state\cite{Laarakkers:1997hb}, and an observation can test a horizonless
object only if its physics fixes that shape. For most proposed horizonless compact objects it does not. Their multipoles depend on free
parameters of the model, such as the compactness of a gravastar and the equation of state of its shell\cite{Pani:2015tga,Uchikata:2016qku}
or the hair of exotic compact objects\cite{Raposo:2018xkf}, and these can be adjusted to agree with a measurement. So far the GW241011
measurement has excluded only models with large deviations, such as classes of rotating boson stars whose quadrupole is several times
Kerr's\cite{Krishnendu:2025rud}.

The black shell\cite{Danielsson:2017riq,Danielsson:2017pvl,Danielsson:2021ykm,Giri:2024cks} is a horizonless object motivated by
string theory. It is a thin shell of matter around a bubble of anti-de Sitter (AdS) space, the AdS interior, with ordinary vacuum outside
(Fig.~\ref{fig:1}). In ref.~\citenum{prdthermal}, which extends earlier work that was perturbative in the
spin\cite{Danielsson:2017pvl,Danielsson:2023onl}, we constructed the rotating black shell by requiring only thermal equilibrium, the state
of maximum entropy that any body left to itself reaches. This condition determines the black shell completely at every spin, with no
free parameter. The result is an object that X-ray astronomy cannot tell from a Kerr black hole but that is more oblate. Its
spin-induced quadrupole is larger than Kerr's in magnitude, by $17\%$ at low spin and by less at higher spin, by $4\%$ at the spin of GW241011's primary
($2.5$--$5.6\%$ across its 90\% credible interval; Fig.~\ref{fig:2}a).

The black shell arises if a vacuum like ours is metastable, as string theory suggests. Gravitational collapse can then trigger the
nucleation of a bubble of AdS space when the collapsing matter reaches its Buchdahl
radius\cite{Buchdahl:1959zz,Danielsson:2017riq,Danielsson:2026hqp}, $9GM/4c^2$, or $9M/4$ in the units $G=c=1$ that we use from here on.
The wall of the bubble is a brane of nearly critical tension. The matter that ends up on it behaves like radiation, with a traceless
stress tensor, and has an entropy comparable to the Bekenstein--Hawking entropy\cite{Danielsson:2017riq}.

\paragraph{Thermal equilibrium determines the black shell.}
Because its matter has an entropy comparable to that of a black hole, it is natural to require that the black shell be in thermal
equilibrium. A self-gravitating body in global thermal equilibrium rotates rigidly, so that all of its matter has the same angular velocity
$\Omega_\infty$ as seen from infinity. Its local temperature $T$ obeys Tolman's law\cite{Tolman:1930zza,Tolman:1930ona,Green:2013ica},
which states that the temperature redshifted to infinity, $T_\infty=T\,|\xi|$, is the same everywhere. Here $|\xi|$ is the norm of the
Killing vector $\xi=\partial_t+\Omega_\infty\partial_\phi$ that moves with the matter, so it is the redshift factor of the matter. The matter of
the black shell is two-dimensional radiation, whose local temperature depends on its energy density $\varepsilon$ as $T\propto\varepsilon^{1/3}$.

When the shell rotates, it raises tides in the AdS interior, which remains a regular vacuum with negative cosmological constant but
acquires Weyl curvature. Because the curvature radius of the interior is microscopic, these tides act on the shell only through the
geometry they induce there. A mass-type tide $\Phi(\theta)$ changes the rate at which clocks on the shell run, and a current-type tide
$W(\theta)$ makes local frames on the shell rotate at a rate that depends on latitude. Without a further condition these tides, and with them the quadrupole, would be free (Methods),
but in equilibrium they must be those for which the matter rotates rigidly and obeys Tolman's law. Together with the vacuum Einstein
equations outside the shell, these conditions determine the black shell uniquely for given mass and angular momentum, on the branch
connected to the static shell. As for a black hole, its temperature and angular velocity are then fixed by $M$ and
$J$\cite{prdthermal}. We have found these solutions both as a series in the spin and nonperturbatively, up to $\chi=0.999$ (Methods).

Although only rigid rotation and Tolman's law are imposed, the black shell has the other properties expected of a body in thermal
equilibrium. Its matter is a perfect fluid, with the same pressure $p=\varepsilon/2$ in every direction along the shell, and it satisfies
the null, weak and dominant energy conditions everywhere. The black shell obeys the first law $dM=T_\infty\,dS+\Omega_\infty\,dJ$ with the
entropy of its matter alone, and any change of the tides at fixed $M$ and $J$ lowers that entropy. The black shell is therefore a local
maximum of the entropy, as stable self-gravitating fluids in equilibrium are\cite{Sorkin:1981wd,Green:2013ica}, and ref.~\citenum{prdthermal}
derives this result for the thin shell.

\paragraph{Every computed multipole is larger in magnitude than Kerr's.}
Once equilibrium has fixed the tides, the multipole moments of the black shell follow from the geometry outside it. For slow rotation
the problem can be solved in closed form, and the quadrupole is $M_2=-1.166\,\chi^2M^3$, so that its ratio to Kerr's,
$\kappa\equiv M_2/M_2^\Kerr$, is $1.166$. A slowly rotating black shell is therefore $17\%$ more oblate than a Kerr black hole of the same
mass and spin. The nonperturbative solutions show that this excess shrinks steadily as the spin grows and vanishes as $\chi\to1$
(Fig.~\ref{fig:2}a and Methods). The two higher moments that we have computed, the current octupole $J_3$ and the mass hexadecapole $M_4$,
are also larger than Kerr's in magnitude at every spin.

The excess has a simple origin. The redshift on the shell is strongest at the equator, where both the gravitational field and the motion of
the matter slow its clocks the most. By Tolman's law the matter is hottest there, and because the energy density of radiation grows with
its temperature, $\varepsilon\propto T^3\propto|\xi|^{-3}$, the matter collects on the equator. This extra mass at the equator flattens the
field of the black shell beyond Kerr's, and the shell itself is also oblate, increasingly so as the spin grows\cite{prdthermal}.

\paragraph{The prediction for GW241011.}
In the inspiral of a binary, the quadrupole of each body changes the pull between the two and so the rate at which the orbit shrinks,
which shifts the phase of the gravitational wave\cite{Poisson:1997ha}. The shift depends on each body's $\kappa$, which is $1$ for a black
hole and larger for a neutron star\cite{Laarakkers:1997hb,Krishnendu:2017shb}. In GW241011 a rapidly spinning black hole
($\chi_1=0.78\pm0.09$) spiralled into a companion of about a third of its mass, and the signal was loud, with a signal-to-noise ratio,
summed over the detectors, of about $36$. The LIGO--Virgo--KAGRA (LVK) Collaboration\cite{LIGOScientific:2025brd} wrote the deviations of
the two bodies, $\delta\kappa_i=\kappa_i-1$, in terms of their symmetric and antisymmetric combinations,
$\delta\kappa_s=(\delta\kappa_1+\delta\kappa_2)/2$ and $\delta\kappa_a=(\delta\kappa_1-\delta\kappa_2)/2$. With $\delta\kappa_a$ set to
zero, so that both bodies have the same $\kappa$, they found $\delta\kappa_s=0.10^{+0.09}_{-0.11}$ (90\% credible). With $\delta\kappa_1$ and
$\delta\kappa_2$ independent the data constrained only the primary, and only broadly ($\delta\kappa_1=0.10\pm0.82$).

For a binary of two black shells each body's $\kappa$ is set by its own spin. At the spin of GW241011's primary the black shell predicts
$\delta\kappa=\kappa-1=+0.039$ ($+0.025$ to $+0.056$ across the 90\% credible interval of the spin), which agrees with both LVK
analyses\cite{LIGOScientific:2025brd,Krishnendu:2025rud}: it lies well inside the bound on $\delta\kappa_1$ and close to the peak of the
posterior of $\delta\kappa_s$ (Fig.~\ref{fig:2}). The two bodies of a black-shell binary would in general have different values of
$\kappa$, but the secondary hardly matters, because its quadrupole enters the phase weighted by the squares of its mass and spin,
$(m_2/M)^2\chi_2^2$. For any spin of the light secondary of GW241011 the effective deviation stays between $+0.035$ and $+0.041$
(Methods). The Bayes factor of the black shell relative to Kerr is about $2.5$, which is not significant, because simulated signals at
this sensitivity give nearly the same posterior for both (Methods).

GW241011 therefore cannot tell the black shell from Kerr. To estimate when an event like it could, we add the quadrupole to the inspiral
phase of a standard waveform model (Methods) and write the deviation of each body as $\delta\kappa_i=A\,[\kappa(\chi_i)-1]$, with the black shell's
$\kappa$ at that body's own spin, so that $A=0$ is Kerr and $A=1$ is the black shell. The expected uncertainty $\sigma(A)$ of a measurement of $A$,
which we estimate from the Fisher matrix, then gives the separation of the black shell from Kerr, $1/\sigma(A)$ standard deviations. For
simulated GW241011 signals this estimate agrees with the full Bayesian posterior to within $20\%$ (Methods and Extended Data
Fig.~\ref{edfig:1}). With LIGO at its planned A+ and A$\#$ sensitivities\cite{Aplus:T1500293,Kuns:2023asharp} a single such event would
leave the black shell within one standard deviation of Kerr, but the Einstein Telescope\cite{Hild:2010id,Punturo:2010zz} would separate
the two marginally and a 40-km Cosmic Explorer\cite{Evans:2021gyd,Reitze:2019iox} clearly ($3.4\sigma$ and $6.8\sigma$;
Fig.~\ref{fig:3}a and Extended Data Table~\ref{tab:forecast}). Because $\kappa(\chi)$ contains no free parameter, the evidence from
different events can also be combined, each at its own spin. Events with primary spins between about $0.5$ and $0.7$ contribute most
(Fig.~\ref{fig:3}b), and about twenty events like GW241011 with a primary spin near $0.6$ would separate the black shell from Kerr by three
standard deviations at A$\#$ sensitivity, and about sixty at A+ (Methods).

\paragraph{A pulsar around Sagittarius~A*.}
A radio pulsar on a tight orbit around Sagittarius~A* (Sgr~A*), the black hole of about four million solar masses at the centre of the
Galaxy, would measure the same quadrupole through the arrival times of its pulses\cite{Wex:1998wt,Liu:2011ae,Psaltis:2015uza}. The
quadrupole adds to the Newtonian pull of Sgr~A* a force that is smaller by a factor $|q|(M/r)^2$, where $q=M_2/M^3$ and $r$ is the distance.
Under the Newtonian pull alone the orbit is an ellipse that closes on itself. A small extra force keeps it from closing, and one may
expect the orbit to turn in each revolution by about the extra fraction of the force times $2\pi$, that is by an angle of order
$2\pi|q|(M/r)^2$. Averaging the extra force over one orbit gives $\Delta\phi\simeq\tfrac{3\pi}{2}|q|(M/p)^2$, where
$p=a(1-e^2)$ is the semi-latus rectum of an orbit with semi-major axis $a$ and eccentricity $e$, which takes the place of the distance
$r$. The pulsar is then displaced along its orbit by about
$a\,\Delta\phi$, so its pulses arrive earlier or later by about $a\,\Delta\phi/c$, and the shift grows with every orbit. For an orbit with a
period of $0.1$\,yr and eccentricity $0.5$, the black shell's excess over Kerr at $\chi=0.6$ adds up to about $0.3$\,s in five years, three
thousand times a timing precision of $0.1$\,ms. Most of this signal, however, looks like the precession caused by frame dragging, which
is a thousand times larger and has to be fitted at the same time, because neither the spin of Sgr~A* nor its direction is known. On an
eccentric orbit part of the signal survives this fit, because the quadrupole force falls off with distance faster than frame dragging and
so acts mostly near periapsis, where it changes the orbit within each revolution in a way that a fitted precession cannot reproduce.

How much of it survives cannot be estimated in this way. For the forecast we therefore integrate the orbit numerically with the
post-Newtonian, frame-dragging and quadrupole forces, compute the arrival times, and fit all parameters together, including the spin of
Sgr~A* and its direction (Methods). Because the timing measures the spin as well, this test again involves no free parameter. The separation grows steeply as the orbit
shrinks, because a shorter orbit turns further in each revolution and completes more revolutions in the same time. In the conservative
analysis, in which the slow precession of the orbit and the amplitudes of the Einstein and Shapiro delays are left free to allow for the
pull of nearby stars on the pulsar, five years of weekly timing on an orbit of eccentricity $0.8$ separate the black shell from Kerr by
about ten standard deviations at $\chi=0.6$ (five at $\chi=0.9$) for a period of half a year, and by several hundred to more than a
thousand for a period of $0.1$\,yr (Fig.~\ref{fig:4}b and Methods). The full timing model gives separations about four times larger for
a half-year orbit and more for shorter ones (Fig.~\ref{fig:4}a). The uncertainty in $\kappa$ grows in proportion to the timing error, so a less precisely timed pulsar would also do: on an orbit of
$0.3$\,yr a precision of $1$\,ms would give three standard deviations at every spin from $0.3$ to $0.9$ in this conservative analysis. No
pulsar is yet known on such an orbit, but finding one is a main aim of the Galactic-centre survey planned with
SKA-Mid\cite{SKAOPulsarScienceWorkingGroup:2025syv}, and estimates of the chance that a pulsar with an orbital period of half a year or less
is found range from a few per cent to about ninety per cent, depending on how many pulsars lie close to Sgr~A*\cite{Hu:2024blq}.

\paragraph{Nearly indistinguishable from Kerr in electromagnetic observations.}
Most electromagnetic observations cannot tell the black shell from a Kerr black hole, because light rings, images and the inner edges of accretion discs
probe the region close to the object rather than its far field, and there the black shell is very close to a Kerr black
hole\cite{prdthermal}. Up to $\chi=0.999$ its light rings, the circular orbits of light that shape its image, lie outside the shell, and
its innermost stable circular orbit (ISCO), where a thin accretion disc ends, lies only $1$--$5\%$ outside Kerr's. No light ray that
grazes the shell reaches a distant observer, so the image of the black shell shows no surface. Like that of a Kerr black hole, it is
bounded by a thin photon ring, formed by light that has circled the object before escaping. The X-ray spectrum of a thin disc around a black shell is that
of a disc around a Kerr black hole of slightly lower spin (by at most $0.016$), and fits to the X-ray spectra of the black-hole binaries
LMC~X-1 and Cyg~X-1 are as good with a black shell as with a Kerr black hole\cite{prdthermal}. Only the shape of this photon ring
differs. For $\chi\gtrsim0.7$, seen more than about $55^\circ$ from the spin axis, no Kerr black hole reproduces it to the precision
expected from very-long-baseline interferometry in space\cite{prdthermal}.

\paragraph{Discussion.}
The black shell has a thermodynamics that parallels that of a black hole without a horizon. Its temperature at infinity is uniform,
as the surface gravity of a black hole is in the zeroth law. The first law holds with the entropy of the matter, and the equilibrium state
maximizes that entropy at fixed $M$ and $J$. Thermal equilibrium also fixes the multipoles of the black shell, and these differ from Kerr's.
If gravitational collapse produces black shells in equilibrium, every compact object in a binary that we now take for a black hole has a
quadrupole larger than Kerr's in magnitude, by $17\%$ at low spin and by $4\%$ at $\chi\approx0.8$ (Fig.~\ref{fig:2}a). A catalogue of binaries at the
sensitivity of planned LIGO upgrades, a single event in Cosmic Explorer (marginally in the Einstein Telescope) or a pulsar around Sgr~A*
could measure this excess. The quadrupole is probably not the only part of the signal in which the black shell differs from Kerr. Its
merger and ringdown, like those of most black-hole mimickers, are expected to differ from those of a black hole, and if they were
understood to the accuracy that gravitational-wave observations require, the full waveform or the ringdown alone could test it as well.
For the black shell these phases depend on its microscopic construction, which we plan to develop in future work. This will allow us to
study its dynamical stability and its merger and ringdown, and to confront them with observations. Only the high-frequency ringdown modes of
a remnant that has settled into equilibrium can already be read off from the light ring of its exterior\cite{Cardoso:2008bp,Giri:2024cks}:
they oscillate slightly more slowly than those of a Kerr black hole of the same mass and spin and decay faster, increasingly so at high
spin. The assumptions behind the prediction, among them stationarity and an infinitely thin shell, and the limits of
the gravitational-wave comparison are discussed in Methods.

{\footnotesize\setlength{\bibsep}{0.5pt plus 0.3pt}
  \bibliographystyle{naturemag}
\bibliography{./refs,natphys_extra}}

\vspace{1em}
\section*{Methods}

\paragraph{Construction.}
We use units with $G=c=1$ and, where convenient, $M=1$. The black shell is a timelike hypersurface $\Sigma$ that separates a stationary,
axisymmetric, asymptotically flat vacuum exterior from an AdS interior with cosmological constant $\Lambda=-3k^2$. Across a thin shell
the induced metric $h_{ab}$ is continuous, and Israel's junction conditions\cite{Israel:1966rt} relate the jump of the extrinsic
curvature to the total stress of the shell,
\begin{equation}
  -8\pi S^a{}_b=[K^a{}_b]-[K]\,\delta^a{}_b,\qquad [X]\equiv X_{\rm out}-X_{\rm in}.
\end{equation}
This total includes the brane, the wall of the AdS bubble, as well as the matter on it. Tracelessness and thermal equilibrium are
properties of the matter alone, and we find which part of the total belongs to the matter from the way the shell forms. While a thin shell
of matter collapses there is no brane and its interior is empty space, so the junction between the exterior and this empty interior gives
the stress of the matter alone. When a bubble of AdS nucleates inside the shell and replaces the empty interior, the brane appears. We
assign to the brane the junction between the AdS interior and the empty interior, which we call the \emph{reference}, and keep for the
matter the junction between the reference and the exterior. With $\Delta^a{}_b\equiv K^a{}_b-K\delta^a{}_b$ the total stress then splits into the matter and the brane,
\begin{equation}
  -8\pi S^a{}_b=\underbrace{(\Delta_{\rm out}-\Delta_{\rm ref})^a{}_b}_{-8\pi S^{{\rm mat}\,a}{}_b}
  +\underbrace{(\Delta_{\rm ref}-\Delta_{\rm AdS})^a{}_b}_{-8\pi S^{{\rm brane}\,a}{}_b}.
\end{equation}
The curvature length $1/k$ of the AdS interior is microscopic, and we work in the limit $kM\to\infty$. The shell then lies far out in
AdS, where $\Delta_{\rm AdS}\simeq-2k\,\delta$, so the brane has a nearly critical tension $k/4\pi$ plus a finite part
$-\Delta_{\rm ref}/8\pi$, the Brown--York quasilocal stress\cite{Brown:1992br} of the vacuum that the AdS interior replaced. The matter stress depends on neither the brane nor the AdS interior, which enters only through the
conformal geometry that it induces on $\Sigma$. Because all three geometries are vacua, no energy flows into the shell from either side,
so the brane and the matter are separately conserved.

\paragraph{The reference.}
For a spherical shell of radius $R$ the reference is flat space, and the matter has energy density
$\varepsilon=[1-(1-2M/R)^{1/2}]/(4\pi R)$ and pressure $p=[(1-M/R)(1-2M/R)^{-1/2}-1]/(8\pi R)$. For two-dimensional radiation,
$p=\varepsilon/2$, which fixes $R=9M/4$, the Buchdahl radius. A rotating shell cannot have a flat reference, because clocks on the shell
run slower at the equator than at the poles, whereas a surface at rest in flat space has the same redshift everywhere. The reference is
therefore the regular vacuum ($\Lambda=0$) inside the shell whose induced metric agrees with that of the shell up to a constant rescaling
of its time. It is flat space deformed by the tidal field of the shell, with frame dragging where the shell has a current-type tide.
Of these solutions we take the one connected to flat space. It has no freedom of its own, so the matter is fully determined by the
geometry, and its tracelessness reads $K_{\rm out}=K_{\rm ref}$ at every point of the shell. The full construction and its assumptions
are given in ref.~\citenum{prdthermal}.

\paragraph{The tidal AdS interior.}
On the shell, the AdS interior is described by the conformal class
\begin{equation}
  h\propto -e^{2\Phi(\theta)}\tilde A^2dt^2+d\Theta^2+\sin^2\Theta\,\big(d\phi'+W(\theta)\,dt\big)^2 .
\end{equation}
$\Phi$ and $W$ are functions of latitude without a constant part, since a constant $\Phi$ rescales $\tilde A$ and a constant $W$ shifts the
rigid rotation. To linear order, a static $l=2$ tide of AdS$_4$ that is regular at the centre gives the boundary tide
$\Phi=\tau P_2(\cos\theta)$\cite{prdthermal}. If the tides are left
free, the solutions are not fixed by $M$ and $J$: at order $\chi^2$ the quadrupole depends linearly on $\tau$, $\delta M_2=-0.6282\,\tau$. A
physical condition is needed to fix $\Phi$ and $W$.

\paragraph{Thermal equilibrium conditions.}
At each point of the shell, the rest frame of the matter is the timelike eigenvector $u\propto\partial_t+\Omega_L\partial_\phi$ of the
$(t,\phi)$ block of $S^a{}_b$, with eigenvalue $-\varepsilon$. The Killing vector $\xi_L=\partial_t+\Omega_L\partial_\phi$ has norm
$|\xi_L|^2=-(h_{tt}+2\Omega_Lh_{t\phi}+\Omega_L^2h_{\phi\phi})$. For radiation in two spatial dimensions $T=\alpha\varepsilon^{1/3}$, where the
constant $\alpha$ drops out of everything that follows. We impose
\begin{equation}
  \varepsilon^{1/3}|\xi_L|=C,\qquad \Omega_L=\Omega_\infty\qquad\text{at every latitude},
\end{equation}
with $C$ and $\Omega_\infty$ unknowns. These are two conditions, one even and one odd in latitude, for the two functions $\Phi$ and $W$, so
the system remains square, and on the branch connected to the static shell the solution is unique for given $M$ and $J$.

\paragraph{Series solution.}
At order $\chi^2$ the junction conditions can be solved in closed form with a Hartle--Thorne exterior\cite{Hartle:1967he,Hartle:1968si}.
This gives the equilibrium tide $\Phi(\theta)=\tau P_2(\cos\theta)$ with $\tau=32(111\ln3-460)\chi^2/[729(135\ln3-172)]=0.6265\chi^2$, $M_2=-1.1660\chi^2M^3$ and a matter anisotropy that vanishes identically. Beyond this order we wrote a
solver\cite{Danielsson:2026code} that expands all fields in the spin to order $\chi^{14}$. At each order the new tide coefficients enter linearly and are fixed by Tolman's law and
rigid rotation. The result for the spin-induced quadrupole is
\begin{multline}
  \kappa(\chi)=1.1660-0.3210\chi^2+0.3119\chi^4-0.3700\chi^6\\
  +0.4998\chi^8-0.7154\chi^{10}+1.0738\chi^{12}+O(\chi^{14}),
\end{multline}
and at low spin $J_3/J_3^\Kerr=1.288$ and $M_4/M_4^\Kerr=1.482$. The current tide $W$ first appears at order $\chi^3$ and is essential: with Tolman's law alone the matter rotates
differentially and the series does not converge. The coefficients alternate in sign, reflecting a singularity near $\chi^2\approx-0.7$, and
we use Pad\'e approximants above $\chi\approx0.5$.

\paragraph{Nonperturbative solution.}
For the full problem we wrote a spectral solver, in which the exterior is solved on a compactified radial grid with $N_s$
points and $N_y$ angular nodes\cite{prdthermal,Danielsson:2026code}. The reference,
which rotates wherever $W\neq0$, is solved on its own interior grid with $N_u$ radial points. The extrinsic curvatures on both sides are
evaluated at each angular node, with Christoffel symbols obtained by automatic differentiation\cite{jax2018github}. The tides are expanded
in Legendre polynomials, $\Phi=\sum_{k=1}^{n_{\rm t}}\phi_k[P_{2k}-P_{2k}(0)]$ and similarly for $W$, with $n_{\rm t}=N_y/4$, and the
equilibrium conditions are imposed on the Legendre coefficients $l\le2n_{\rm t}$ of their residuals. Imposing them node by node fails,
because grid-scale noise in the Tolman combination then drives tides of order unity. After convergence, Tolman's law and rigid rotation
hold at all nodes to $10^{-6}$ and $10^{-7}$, respectively. Newton's method uses the exact Jacobian, and the family is continued in spin
and, near extremality, in the lapse at the equator.

\paragraph{Convergence.}
Refining all three grids together, from $48\times28\times21$ to $80\times56\times33$, reduces the change by a factor of $30$--$100$ at each
step, and the last step changes $\kappa$ by at most $3\times10^{-9}$ up to $\chi=0.95$. The number of tide modes sets the remaining plateau
($1.5\times10^{-6}$ at $\chi=0.95$ for $n_{\rm t}=8\to12$), whereas $N_s$ is not limiting and $N_u$ matters only above $\chi\approx0.6$. Near
extremality two finer grids ($72\times96\times61$ with $n_{\rm t}=30$, and $80\times112\times71$ with $n_{\rm t}=34$) agree to better than
$10^{-6}$ in the spin and in the three multipole ratios, and their solutions satisfy the equilibrium conditions to $10^{-3}$ or better up to
$\chi=0.999$, the highest spin we use. At $\chi=0.1$ the series and nonperturbative solutions agree to $8\times10^{-13}$ in the equatorial
radius.

\paragraph{Maximum entropy.}
The entropy of two-dimensional radiation is $S=\tfrac{3}{2\alpha}\int\varepsilon^{2/3}u^t\sqrt{-h}\,d\theta\,d\phi$, and we have tested in several ways that the black shell
maximizes it. (i) Along the family, $dM=T_\infty dS+\Omega_\infty dJ$ holds with the entropy of the matter alone, to a relative residual of at
most $10^{-7}$ for $\chi=0.1$--$0.8$, so the brane and the AdS interior do no net work between equilibria. (ii) At fixed $M$ and $J$ we
perturb the tides away from their equilibrium values and re-solve the junction. The gradient of the entropy with respect to all
$2n_{\rm t}=16$ tide modes, obtained by implicit differentiation, vanishes to $\lesssim10^{-9}$ in the resolved modes, and the $16\times16$
Hessian is negative definite at $\chi=0.3$, $0.7$ and $0.9$. (iii) A first-variation identity, from which the brane and the AdS
interior drop out, shows that every equilibrium shell is an entropy extremum\cite{prdthermal}. At $\chi=0$ the second variation is negative for every tidal mode, which can be shown
analytically, and at nonzero spin the matrix of second derivatives is negative definite up to $\chi=0.994$ (ref.~\citenum{prdthermal}). The maximum is local and holds among
stationary configurations, but in the radial direction the static shell is an entropy minimum, which is the thermodynamic counterpart of its
known radial instability when the brane and the matter do not exchange energy\cite{Danielsson:2017riq,Danielsson:2021ykm}.

\paragraph{Spin-induced quadrupole in the gravitational waveform.}
In the inspiral, the quadrupole of body $i$ enters the phase at second post-Newtonian (2PN) order\cite{Poisson:1997ha,Krishnendu:2017shb} through
$\sigma_{\rm qm}\propto\sum_i\kappa_iX_i^2\chi_i^2\big[3(\hat s_i\cdot\hat L)^2-1\big]$, with $X_i=m_i/M$.
The LVK analysis\cite{LIGOScientific:2025brd} adds $\delta\kappa_i$ to the IMRPhenomXPHM model, with uniform priors on $[-500,500]$, and
reports two runs: one with $\delta\kappa_1$ and $\delta\kappa_2$ independent, and one with a common shift $\delta\kappa_1=\delta\kappa_2=\delta\kappa_s$
($\delta\kappa_a=0$). We use the public posterior samples\cite{LVK:2025zenodo241011} and evaluate the shell's $\kappa(\chi_1)$ from the
nonperturbative table by linear interpolation between its solutions, which are spaced by $0.01$ in spin. Over the central 90\% interval of the primary's spin in the symmetric run,
$[0.705,0.853]$, the prediction is $\delta\kappa\in[+0.025,+0.056]$, with $+0.039$ at the median (Fig.~\ref{fig:2}c). Because $\delta\kappa_s$
is correlated with $\chi_1$ (correlation coefficient $0.63$), we also evaluate the prediction at each posterior sample's own spin. The residual
$\delta\kappa_s-\delta\kappa_{\rm shell}(\chi_1)$ then has its median at $+0.056$ and its central 90\% interval from $-0.068$ to $+0.160$,
close to the comparison in Fig.~\ref{fig:2}c, with zero well inside.

Neither hypothesis has a free parameter, so we compare them by the Bayes factor $B$ of the black shell relative to Kerr. With the uniform
prior on $\delta\kappa$, $B$ is the posterior density of the residual between the measured deviation and the black-shell prediction at zero,
divided by the posterior density of $\delta\kappa$ at zero (a generalized Savage--Dickey ratio). For the symmetric run the prediction is the
effective deviation $\delta\kappa_{\rm eff}$ of both bodies defined in the next paragraph, evaluated at each sample's spins and spin
orientations, and we find $B=2.5$. For the primary in the independent run it is $\delta\kappa_{\rm shell}(\chi_1)$ at each sample's spin,
with $\delta\kappa_2$ marginalized, and we find $B=1.5$. Neither is
significant. In our simulated signals at O4 sensitivity (see below) the posterior on $A$ is about ten times wider than the separation of the
two hypotheses, and $B$ stays within $3\%$ of one whether the injected signal is a black shell or Kerr. The factor of $2.5$ for GW241011 is
set by the shape of this one posterior near zero, which also makes it vary from $1.9$ to $2.8$ for kernel widths from $0.03$ to $0.005$, and
does not indicate a preference for either object.

\paragraph{The secondary.} In a binary of two black shells the secondary has its own $\kappa_2=\kappa(\chi_2)$, which differs from
$\kappa_1$, so the symmetric run, with $\delta\kappa_a=0$, does not represent the black-shell hypothesis exactly. Weighting each body by its
contribution to the 2PN phase, $w_i=X_i^2\chi_i^2\big[3(\hat s_i\cdot\hat L)^2-1\big]/2$, which is $X_i^2\chi_i^2$ for aligned spins, with $X_1\approx0.78$ and $X_2\approx0.22$, gives the effective
deviation $\delta\kappa_{\rm eff}=(w_1\delta\kappa_1+w_2\delta\kappa_2)/(w_1+w_2)$ that the symmetric run measures. Because the secondary is
light and $\chi^2\delta\kappa(\chi)\le0.03$ at every spin, its contribution is small: at the median spin of the primary, $\delta\kappa_{\rm eff}$
lies between $+0.035$, for a rapidly spinning secondary, whose $\delta\kappa_2$ tends to zero, and $+0.041$, for $\chi_2\approx0.5$.

\paragraph{Forecast.}
We describe the deviation by an amplitude $A$, with $\delta\kappa_i=A[\kappa(\chi_i)-1]$ for each body at its own spin, so that $A=0$ is Kerr
and $A=1$ the black shell. In the TIGER parametrization of LVK's public framework, the quadrupole rescales the 2PN and 3PN spin--spin
coefficients of the inspiral phase of IMRPhenomXPHM. For GW241011 these coefficients act only below about $207$\,Hz in the dominant harmonic;
above it the accumulated deviation is held fixed. We give the forecast for the full band, from $20$\,Hz ($10$ or $5$\,Hz for future
detectors) to $2048$\,Hz, and with the likelihood cut at $458$\,Hz, the frequency of the dominant harmonic at the innermost stable circular
orbit of a black shell with the primary's mass and spin. With the cut, the merger and ringdown, which are not known for a black shell, play
no part.

The source is LVK's maximum-likelihood GW241011 signal, at its distance of $231$\,Mpc and with its sky position and orientation. The networks
are LIGO Hanford and Livingston at A+ or A$\#$ sensitivity\cite{Aplus:T1500293,Kuns:2023asharp} with Virgo at design sensitivity, the
Einstein Telescope (ET-D triangle)\cite{Hild:2010id}, one 40-km Cosmic Explorer\cite{Evans:2021gyd} and, for O4, LVK's noise curves for
GW241011 (Extended Data Table~\ref{tab:forecast}). The Fisher matrix includes all 16 parameters of a precessing binary. We compute it with the
analytic (multiple-scale) precession angles of IMRPhenomXPHM, for which halving the finite-difference steps changes the widths by less than
$5\%$. The numerically integrated angles of the default version give the waveform small jumps at isolated values of the spins, across which
a finite difference is unreliable ($\sigma(A)$ then changes by up to $40\%$ when the steps are halved). Sampling is insensitive to such
jumps, so the sampled posteriors below use the default version; they are $1.0$ and $1.2$ times as wide as the Fisher widths.

\paragraph{An independent waveform implementation.}
As a check of the TIGER results we also wrote the quadrupole directly as the post-Newtonian phase $\phi_Q(f)$ that the spin-induced
moments add at 2PN and 3PN order. We apply it to every harmonic $(\ell,m)$ of IMRPhenomXPHM as a factor $\exp[-i(m/2)\,\phi_Q(2f/m)]$ and let
it grow up to $458$\,Hz, which is the form used for neutron stars in the public PhenomX models. Unlike the TIGER deviation, which is frozen
above $207$\,Hz, this phase keeps growing up to the cut, so it gives widths $1.4$ to $1.9$ times smaller than TIGER in the same band
($\sigma(A)=8.9$ at O4, against $15.3$). Adding the 3.5PN spin--spin tail and the spin-cubed terms, in which the shell's octupole also
enters, makes the widths $1.1$ to $1.4$ times larger than TIGER's (Extended Data Table~\ref{tab:forecast}). The TIGER forecasts thus lie
between the two versions of the analytic model.

\paragraph{Combining events.}
Since $A$ is the same for every event, independent events add their Fisher information, $\sigma_N^{-2}=\sum_i\sigma_i^{-2}$, and $N$ events
with equal $\sigma(A)$ separate the black shell from Kerr by three standard deviations when $N=[3\sigma(A)]^2$. To see which events contribute
most, we repeat the forecast for the GW241011 source with the primary's spin varied from $0.3$ to $0.95$ and all other parameters fixed
(Fig.~\ref{fig:3}b). The width $\sigma(A)$ is smallest for $\chi_1\approx0.6$, where it is $2.5$ (full band) and $2.7$ (inspiral only) at A+,
and $1.36$ and $1.46$ at A$\#$. In the Fisher approximation $56$ to $67$ such events are then needed at A+ and $17$ to $19$ at A$\#$, and
about $1.4$ times as many if the sampled posteriors are $1.2$ times wider than the Fisher widths, as at O4 sensitivity. Because $\sigma(A)$
scales inversely with the signal-to-noise ratio at fixed source parameters, fewer, louder events can replace more numerous ones. We have not
modelled the population of binaries, so these numbers indicate the size of the catalogue needed rather than a forecast for a particular
observing run.

\paragraph{Simulated signals.}
We injected the GW241011 signal into zero noise with LVK's noise curves (network signal-to-noise ratio $34.5$), once as a black shell ($A=1$)
and once as Kerr ($A=0$), and recovered it with nested sampling (dynesty, 500 live points), a uniform prior $A\in[-50,50]$ and LVK's priors
for the other parameters. With the TIGER parametrization and the full band, $20$--$1792$\,Hz, both injections give $\sigma(A)=10.7$, against
a Fisher estimate of $10.9$, and the posterior densities at $A=1$ and $A=0$ agree to within $3\%$. Mapped to $\delta\kappa_s$, the
black-shell injection gives $\delta\kappa_s\in[-0.39,+0.64]$ (90\%), five times wider than the published posterior of the real event. With
the likelihood cut at $458$\,Hz the width grows to $\sigma(A)=18.0$ (Fisher $15.3$), because the merger, although it contains no quadrupole
term, fixes the masses and spins with which $A$ is correlated. In both bands the black-shell and Kerr injections give the same posterior,
with widths $1.0$ and $1.2$ times the Fisher estimates (Extended Data Fig.~\ref{edfig:1}).

The analytic phase model, used as a check, gives $\sigma(A)=12.5$ and $11.9$ for the two injections (Fisher $8.9$), again the same for both
and $1.4$ times the Fisher width. With that model the median of $A$ lies near $-8$ for both injections, $0.6$ standard deviations below zero.
The likelihood maximized over the other parameters peaks at the injected value and is nearly symmetric about it, so the offset comes from the
spin priors, which give more volume to the larger spin tilts that accompany negative $A$. At higher signal-to-noise ratio the posterior
narrows and the priors matter less, so we expect the Fisher estimate to become more accurate for future detectors.

\paragraph{The published LVK analysis.} Public LALSuite does not include the spin-induced quadrupole in IMRPhenomXPHM. Recomputing the
likelihood at LVK's posterior samples, with LVK's data settings, noise curves and calibration parameters, we cannot reproduce it by
rescaling the 2PN and 3PN coefficients of the inspiral, which in IMRPhenomXPHM act only below about 207\,Hz. Applying the analytic
quadrupole phase to every harmonic at all frequencies reproduces it much better, though not exactly. With that version the Fisher width of
$\delta\kappa_s$ for GW241011 is $0.17$, compared with $0.35$ for the inspiral alone and $0.063$ for the published posterior. Adding the quadrupole to the spin-precession equations, in a patched
LALSimulation, changes neither the agreement nor the Fisher width. The same gap appears for a published injection: for the
$q=5$ case of the methods paper behind LVK's test\cite{Divyajyoti:2023rht}, recovered as there with the aligned-spin model, our
sampled 90\% bound on $\delta\kappa_s$ is $0.65$, against their $0.18$. We do not know what the private implementation adds to the
textbook term.

\paragraph{Pulsar timing around Sgr~A*.}
We treat the pulsar as a test particle in the vacuum exterior of a body with mass $M=4.3\times10^6M_\odot$, spin $J=\chi M^2$ and quadrupole
$M_2=-\kappa\chi^2M^3$. In harmonic coordinates its acceleration is\cite{Will:2007pp,Merritt:2009ex}
\begin{multline}
  \ddot{\bm x}=-\frac{M}{r^2}\bm n+\bm a_{\rm 1PN}+\bm a_{\rm 2PN}
  +\frac{2}{r^3}\Big[\bm v\times\bm J-3(\bm n\cdot\bm J)\,\bm v\times\bm n\Big]\\
  +\nabla\!\left[\frac{M_2\,P_2(\bm n\cdot\hat{\bm s})}{r^3}\right],
\end{multline}
where $\bm n=\bm x/r$, $\bm v=\dot{\bm x}$, $\hat{\bm s}$ is the direction of the spin, $\bm a_{\rm 1PN}$ and $\bm a_{\rm 2PN}$ are the test-mass
post-Newtonian terms of Schwarzschild, the third term is the Lense--Thirring acceleration and the last the Newtonian quadrupole. We integrate the
orbit numerically for five years, so that every periodic and secular effect of these terms is kept, and compute the arrival times with the
Roemer, Einstein and leading Shapiro delays. The Fisher matrix of 261 weekly arrival times with $100\,\mu$s errors gives the uncertainties of 13
parameters: the pulsar's spin frequency and spin-down, a time offset, $M$, the orbital period $P_b$, the eccentricity $e$, the three angles of
the orbit relative to the spin, the initial mean anomaly, $\chi$, $\kappa$ and the angle between the spin and the line of sight. In the
conservative analysis we also fit a rotation of the orbit linear and quadratic in time and free amplitudes of the Einstein and Shapiro delays.
This absorbs the secular precession that perturbations by nearby stars would cause\cite{Liu:2011ae}, so that $\kappa$ is measured from its
signature within each orbit. We scanned $P_b=0.1$, $0.3$ and $0.5$\,yr, $e=0.5$ and $0.8$, $\chi=0.2$--$0.9$ and 16 isotropic orientations of
the spin (768 forecasts). For $e=0.8$ the separation $(\kappa_{\rm shell}-1)/\sigma_\kappa$ in the conservative analysis ranges from $11$
($P_b=0.5$\,yr) to $1500$ ($P_b=0.1$\,yr) at $\chi=0.6$, where it peaks, and from $5$ to $450$ at $\chi=0.9$ (medians over orientations). A less
eccentric orbit, $e=0.5$, needs a period of about $0.1$\,yr. All uncertainties scale linearly with the timing precision $\sigma_t$, so a separation $s$ at $100\,\mu$s becomes $3\sigma$ ($5\sigma$) at
$\sigma_t=100\,\mu{\rm s}\times s/3$ ($s/5$). For $e=0.8$ in the conservative analysis this is $0.36$\,ms ($0.21$\,ms) at $P_b=0.5$\,yr and
$\chi=0.6$ and $0.15$\,ms ($0.09$\,ms) at $\chi=0.9$, and $2.5$\,ms ($1.5$\,ms) and $1.0$\,ms ($0.6$\,ms) at $P_b=0.3$\,yr. For $e=0.5$
and $P_b=0.1$\,yr it is $2.0$\,ms ($1.2$\,ms) at $\chi=0.6$ and $0.7$\,ms ($0.4$\,ms) at $\chi=0.9$. These are medians over the spin
orientations, and for the least favourable sixth of the orientations the required precision is $1.7$ to $2.5$ times finer. The secular rates of each force term agree with the textbook rates to $10^{-3}$ or better,
and the uncertainties change by 1--3\% when all finite-difference steps change by a factor of ten. Our uncertainties of $M_2/M^3$ and $\chi$
agree within a factor of about two with a recent full numerical timing model\cite{Hu:2026zcb}, and our spin uncertainty at the reference orbit
of ref.~\citenum{Liu:2011ae} agrees with theirs within a factor of $1.5$. Not included are lensing, the spin and quadrupole terms in the
propagation delay, proper motion, red timing noise and the perturbing stars themselves.

\paragraph{Electromagnetic observables.}
Geodesics, light rings, ISCOs and images are computed in the exterior with the geodesic integrator of ref.~\citenum{prdthermal}. To test for
a visible limb, we launch rays tangent to the shell in 36 directions at every latitude node and trace them in both time directions; none
escapes in both directions at $\chi=0.93$--$0.999$. Thin-disc spectra (Novikov--Thorne\cite{Novikov:1973kta,Page:1974he}, zero torque at the
ISCO, colour correction $1.7$) are ray-traced at 21 spins up to $\chi=0.994$ and four inclinations ($27.5^\circ$, $36.4^\circ$, $47^\circ$
and $60^\circ$) and fitted with a grid of 27 Kerr spins. The fits of NICER and NuSTAR spectra of LMC~X-1 and Cyg~X-1 with the black shell and with Kerr are described in
ref.~\citenum{prdthermal}.

\paragraph{Limitations.}
(1) The solutions are stationary, axisymmetric and equatorially symmetric, and the shell is infinitely thin. (2) The AdS interior carries
no angular momentum and enters only through its conformal boundary ($kM\to\infty$). (3) The traceless matter is two-dimensional radiation,
and the brane and the AdS interior carry no entropy. (4) The entropy maximum is local and holds among stationary configurations. (5) Horizonless objects with an ergoregion can be
unstable, because waves trapped between the ergoregion and a reflecting surface are amplified\cite{Friedman:1978ygc}. The black shell has
an ergoregion above $\chi=0.585$. The instability requires the surface to reflect, and absorption of as little as $0.4\%$ of the incident
radiation at the surface quenches it completely\cite{Maggio:2017ivp}. The matter on the black shell is a high-entropy gas that absorbs
whatever reaches it, which is why the shell is as dark as a black hole\cite{Danielsson:2017pvl}. Its absorption therefore exceeds this
threshold by a wide margin, and we do not expect an ergoregion instability, although the threshold has been computed for surfaces just
outside the would-be horizon rather than at the Buchdahl radius. (6) The gravitational-wave comparison uses posteriors that assume a
black-hole merger and ringdown and that model $\kappa$ only in the inspiral. The tidal deformability and the absorption at the surface,
which also differ for a black shell, are not modelled. (7) The quadrupole term of the published LVK analysis is not public, and our
forecast, which applies our own implementation of it in the inspiral only, gives wider posteriors than the published ones. Restricting
the quadrupole to the inspiral is appropriate for an object whose merger differs from that of a black hole.

\section*{Data availability}
The LVK posterior samples are available from Zenodo (doi:10.5281/zenodo.17343574)\cite{LVK:2025zenodo241011}. All results and figure data are
openly available together with the code (see Code availability). Source data are provided with this paper.

\section*{Code availability}
All code, results and figure data are openly available at \url{https://github.com/goodmoonmountain/rotating-black-shells}\cite{Danielsson:2026code},
together with a methods document that describes how the code works and how to reproduce
every result and figure.

\section*{Acknowledgements}
We are grateful to Alejandro C\'ardenas-Avenda\~no, Will East, Achamveedu Gopakumar, Bengt Gustafsson, Luis Lehner, Frans Pretorius and Nils Siemonsen for useful discussions.
U.D. would like to thank Kungliga Fysiografiska s\"allskapet i Lund and Olle Engkvists Stiftelse for support. The work of S.G. is funded by
Olle Engkvists Stiftelse. S.G. acknowledges the computing resources of project UPPMAX 2026/1-334, provided by Uppsala University at UPPMAX.
We used Claude (Anthropic) to explore solution strategies, assist with the development and debugging of the analysis code, and help prepare
the manuscript. We independently verified all scientific arguments, derivations, results, and code, and take full responsibility for the
contents of this paper.

\section*{Author contributions}
Both authors contributed equally and are listed alphabetically.

\section*{Competing interests}
The authors declare no competing interests.

\onecolumn
\section*{Extended Data}
\captionsetup{font=scriptsize}
\renewcommand{\figurename}{Extended Data Fig.}
\renewcommand{\tablename}{Extended Data Table}
\setcounter{figure}{0}

\begin{table}[H]\centering\small
  \caption{\textbf{Forecast separation of the black shell from Kerr for a GW241011-like source.} Fisher-matrix uncertainty $\sigma(A)$
    and separation $1/\sigma(A)$ in standard deviations ($A=0$ for Kerr, $A=1$ for the black shell). The main results use the quadrupole in
    the 2PN and 3PN inspiral coefficients of IMRPhenomXPHM, with the parametrization of LVK's public TIGER framework, for the full signal
    and for the inspiral only ($f<458$\,Hz). As a check, the last two columns use the analytic 2PN and 3PN quadrupole phase up to
    $458$\,Hz, without and with the 3.5PN terms (Methods). At O4 sensitivity, full Bayesian posteriors of simulated signals are $1.0$ (full
    signal) and $1.2$ (inspiral only) times as wide as the TIGER Fisher estimates, and $1.4$ times for the analytic phase.}
  \label{tab:forecast}
  \begin{tabular}{lcccccc}
    \toprule
    & \multicolumn{2}{c}{TIGER, full} & \multicolumn{2}{c}{TIGER, $f<458$\,Hz} & \multicolumn{2}{c}{check: analytic phase, $\sigma(A)$}\\
    Network & $\sigma(A)$ & separation & $\sigma(A)$ & separation & 2PN+3PN & +3.5PN\\
    \midrule
    O4 (as observed)        & 10.9  & 0.09 & 15.3  & 0.07 & 8.92  & 19.2\\
    LIGO A+                 & 2.99  & 0.33 & 3.48  & 0.29 & 1.80  & 3.82\\
    LIGO A$\#$              & 1.62  & 0.62 & 1.86  & 0.54 & 0.976 & 2.06\\
    Einstein Telescope      & 0.292 & 3.4  & 0.301 & 3.3  & 0.221 & 0.402\\
    Cosmic Explorer (40 km) & 0.146 & 6.8  & 0.150 & 6.7  & 0.108 & 0.207\\
    \bottomrule
  \end{tabular}
\end{table}

\begin{figure}[H]\centering\includegraphics[width=0.92\textwidth]{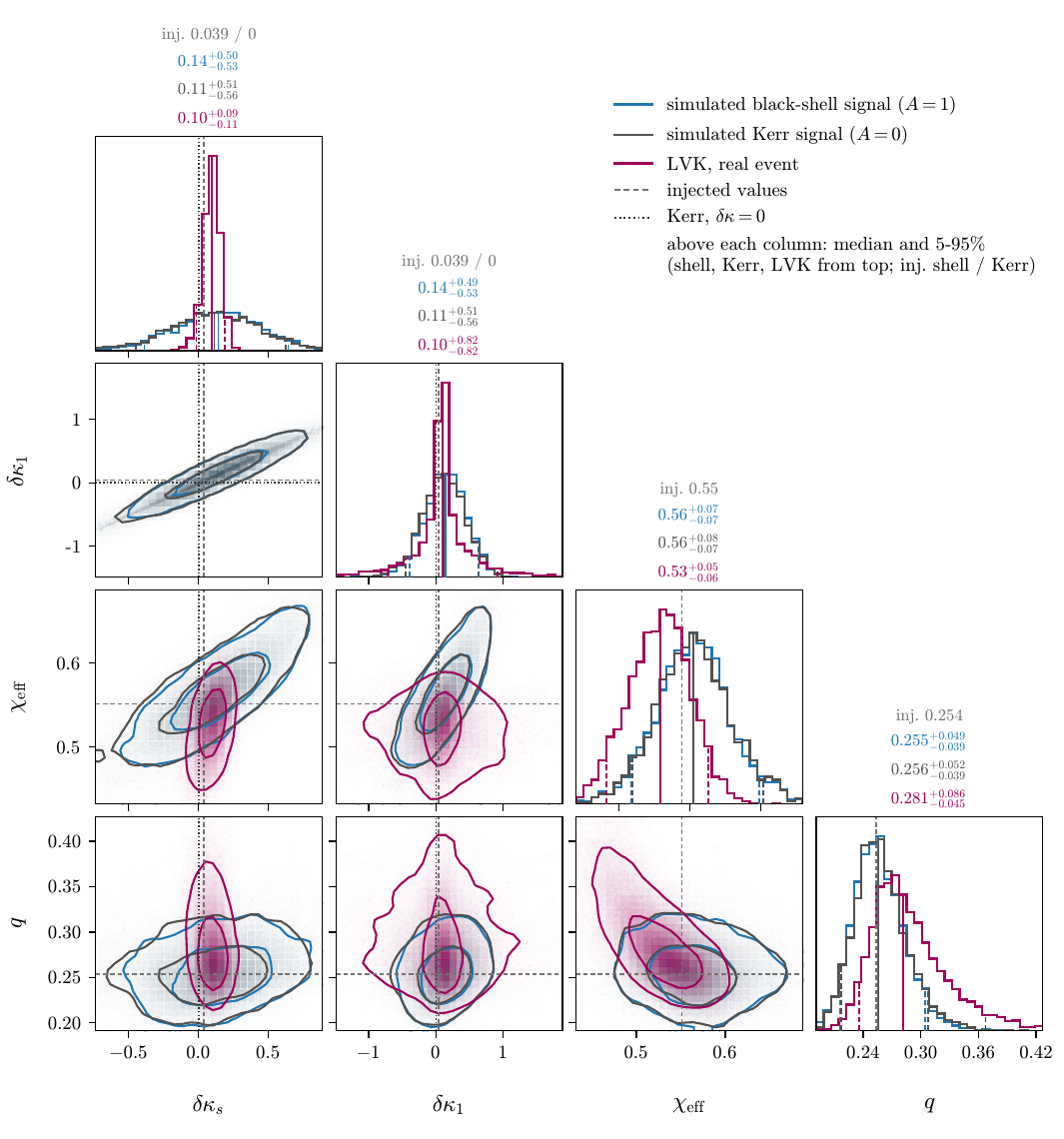}
  \caption{\textbf{Simulated GW241011 signals.} Posteriors of $\delta\kappa_s$, $\delta\kappa_1$, the effective spin $\chi_{\rm eff}$
    and the mass ratio $q$ for GW241011 simulated without noise at O4 sensitivity, once as a black shell (blue) and once as Kerr (grey),
    and recovered with the TIGER parametrization over the full band, together with the LVK posterior of the real event (magenta). LVK's $\delta\kappa_s$ and $\delta\kappa_1$ come from separate runs,
    with a common and with independent deviations, so they have no joint contour; $\delta\kappa_2$ is not shown because its posterior fills the
    prior. Contours
    enclose 50\% and 90\%. In the histograms, solid lines mark medians and dashed lines the 5th and 95th percentiles. Above each column are
    the medians and 90\% intervals and the injected values. The two simulated signals give the same posterior, so the quadrupole of the
    black shell cannot be measured from such an event at this sensitivity.}
  \label{edfig:1}
\end{figure}

\end{document}